**RESEARCH ARTICLE**

# Algorithmic error mitigation for Quantum Vector Symbolic Architectures through iterative retraining

Fabio Cumbo [1], Varun Puram [1,2], Bryan Raubenolt [1], Jayadev Joshi [1], Abu Kaisar Mohammad Masum [3], Sercan Aygun [3], Daniel Blankenberg [1,4,*]

[1] Computational Life Sciences, Cleveland Clinic Research, Cleveland Clinic, Cleveland, OH 44195, USA
[2] Department of Computer Science, Middle Tennessee State University, Murfreesboro, TN 37132, USA
[3] School of Computing and Informatics, University of Louisiana at Lafayette, Lafayette, LA 70504, USA
[4] Department of Molecular Medicine, Cleveland Clinic Lerner College of Medicine, Case Western Reserve University, Cleveland, OH 44195, USA

[*] To whom correspondence should be addressed:
Daniel Blankenberg[1,3], Computational Life Sciences, Cleveland Clinic Research, Cleveland Clinic, 9500 Euclid Avenue, NA2, Cleveland, OH 44195, USA.
Email: blanked2@ccf.org

## ABSTRACT

Quantum Vector Symbolic Architectures (QHDC) enable exponential state-space compression for neuromorphic computing, but executing Multiply-Add-Permute operations on Noisy Intermediate-Scale Quantum (NISQ) hardware remains challenging. Conventional designs rely on Linear Combination of Unitaries (LCU) for bundling, Quantum Fourier Transforms (QFT) for permutation, and multi-controlled Hadamard tests for similarity, incurring prohibitive circuit depths and ancilla overhead.

We redesign QHDC around Symbolic Phase Accumulation (SPA), which shifts bundling from quantum adders to classical unitary synthesis. Compiling $M$ vectors into one diagonal operator makes bundling cost independent of $M$. Paired with a digital modulo-2N permutation and a control-free *compute-uncompute* similarity test, SPA uses only 12–14 two-qubit gates and zero ancillas on a 4-qubit register for bundles up to $M=128$, versus over 36,000 two-qubit gates for an LCU multiplexer at $M=16$.

Sweeping hypervector dimensionality ($D$) and input resolution maps the NISQ operating envelope: noise-free accuracy peaks at $D=32$, while noisy performance degrades monotonically with two-qubit gate count. At $D=512$, 1,020 two-qubit gates collapse accuracy to chance, isolating $D=8$ to 32 as the NISQ-viable regime.

This depth compression enables iterative retraining directly on quantum hardware. Closing the training loop through the noisy channel acts as intrinsic error mitigation, adapting decision boundaries to the device’s decoherence signature. Unlike ideal retraining, hardware-in-the-loop retraining on an IBM Heron processor recovers roughly half the accuracy lost to noise (+0.112 held-out ROC-AUC; +0.098 overall accuracy), showing quantum neuromorphing models can intrinsically compensate for hardware errors.

# INTRODUCTION

The convergence of neuromorphic architectures and quantum information science represents one of the most promising frontiers in high-performance computing. As the limitations of classical architectures become increasingly apparent in data-intensive tasks, Hyperdimensional Computing (HDC), also known as Vector Symbolic Architectures (VSA), has emerged as a robust paradigm for cognitive modeling and machine learning [1–6]. HDC operates on high-dimensional holographic vectors, where information is distributed across thousands of components, granting the system inherent error tolerance and the ability to manipulate complex data structures via a well-defined algebra [7–11]. Simultaneously, the advent of Noisy Intermediate-Scale Quantum (NISQ) devices has spurred the search for algorithms that can leverage the exponential state space of quantum systems while remaining resilient to the significant noise profiles of current hardware [12–14].

In recent work, we established the framework of Quantum Hyperdimensional Computing (QHDC), demonstrating a formal isomorphism between the algebraic operations of HDC and the native unitary transformations of quantum mechanics [15]. By mapping classical hypervectors to phase-encoded quantum states, QHDC theoretically enables the storage and manipulation of exponentially large data structures within a logarithmic number of qubits [16–19]. However, the physical realization of this framework has faced a critical architectural bottleneck: *the implementation of the bundling operation*.

In classical HDC, bundling (the element-wise addition of bipolar vectors) is a trivial operation used to construct prototypes and update models [20]. In the quantum domain, realizing this addition via the canonical LCU method is computationally prohibitively expensive [21,22]. LCU requires deep circuits with complex multi-controlled logic and ancillary qubits that scale with the number of vectors being bundled, made deterministic only through Oblivious Amplitude Amplification [23,24]. On NISQ devices, the depth of these circuits quickly exceeds the coherence time of the qubits, resulting in outputs dominated by noise [12]. This bottleneck has restricted QHDC to static inference tasks, rendering dynamical learning processes, such as iterative retraining, which requires repeated addition and subtraction of vectors, practically infeasible. Removing it is what makes the central question of this paper answerable: whether a model retrained through the noisy device, rather than against ideal logic, learns to compensate for that device’s errors.

We make three contributions:

1. Symbolic Phase Accumulation (SPA), a unitary construction for vector bundling that shifts accumulation logic from physical superposition to unitary synthesis, decoupling circuit depth from the number of constituent vectors and eliminating ancillary overhead. We pair it with a fully digital modulo-$2^N$ permutation, replacing QFT-based cyclic shifts, and a compute-uncompute similarity test that avoids all controlled operations.
2. An empirical characterization of the NISQ-viable operating regime. Sweeping hypervector dimensionality and input resolution under both ideal and device calibrated noise model, we show that the dimensionality (D) maximizing noiseless accuracy is not the one that survives execution, and we quantify the two-qubit-gate budget at which the model collapses to chance.
3. Iterative retraining as intrinsic algorithmic error mitigation, demonstrated on hardware. We close the retraining loop through the noise channel itself; the model is optimized to survive the channel rather than the noise being filtered from its output. In a controlled three-arm experiment over 83 replicates under a device-calibrated noise model, this improves held-out accuracy where retraining against ideal logic does not (+0.044 versus +0.002 AUC), with the benefit growing with circuit depth to +0.128 at $D=32$. We then execute the same loop on an IBM Heron processor, where retraining through the device improves held-out AUC by +0.112 and accuracy by +0.098, and we identify the protocol conditions (i.e., training-set size, circuit fusion, learning rate and the choice of stopping criterion) that determine whether it does.

Quantitatively, SPA holds the bundling circuit at 12-14 two-qubit gates on a 4-qubit register across bundles of 2 to 128 vectors, against 36,536 for the LCU multiplexer at 16 vectors. In ideal simulation, the resulting classifier reaches AUC 0.944 on MNIST 3-vs-6 at D=32; under the device noise model this falls to 0.734, a degradation that tracks two-qubit-gate count across the entire sweep. Retraining through that same noise model recovers +0.128 AUC at D=32, in every one of ten replicates, roughly ten times what retraining against a noiseless simulator achieves on the identical model and data. On hardware, six paired replicates on an IBM Heron processor recover +0.112 AUC, about 85% of what the device’s own noise model predicts.

## METHODS

This study advances the QHDC framework by introducing a resource-efficient arithmetic architecture that overcomes the scaling limitations of prior implementations. While previous iterations relied on Linear Combination of Unitaries (LCU) combined with Oblivious Amplitude Amplification (OAA) for vector bundling, a strategy that incurs prohibitive circuit depth and ancilla overhead, we herein define SPA. This novel unitary construction decouples circuit complexity from the number of bundled vectors, rendering the element-wise addition and subtraction operations required for model updates tractable on NISQ devices. Consequently, we introduce the iterative retraining protocol, a learning cycle executed directly on the physical quantum hardware. We detail how this protocol leverages the efficiency of the new operator to refine a QHDC classification model, demonstrating its function as an intrinsic algorithmic error mitigation strategy that suppresses hardware noise while maximizing the signal-to-noise ratio of the prediction.

### Quantum Hyperdimensional Computing (QHDC)

The foundation of this study is the QHDC framework, a paradigm that establishes a formal isomorphism between the algebraic operations of VSA and the native state transformations of quantum mechanics [15]. Unlike hybrid approaches that merely utilize quantum subroutines for specific tasks, QHDC maps the entire VSA algebra, including representation, composition, and manipulation, onto the Hilbert space of a qubit register. This section summarizes the core definitions of the framework as established in prior work, providing the theoretical baseline upon which the proposed algorithmic error mitigation strategy is built.

**Hypervector encoding** – The fundamental data structure of QHDC is the hypervector, a high-dimensional holographic representation of information. We employ a phase-encoding strategy to map classical bipolar hypervectors $v \in \{-1, +1\}^D$ onto the state space of an $N$-qubit system, where $N = \lceil log_2 D \rceil$ [15,25].

In this scheme, the binary information of the hypervector is not encoded in the probability amplitudes (which would require state tomography to retrieve), but rather in the relative phases of the computational basis states. A classical vector component $v_k$ is mapped to a phase $\theta_k$, such that $v_k = +1 \rightarrow \theta_k = 0$ and $v_k = -1 \rightarrow \theta_k = \pi$. The resulting quantum state $|\psi_v\rangle$ is a uniform superposition defined as:

$$\text{(Eq. 1)} \quad |\psi_v\rangle = \frac{1}{\sqrt{D}} \sum_{k=0}^{D-1} e^{i\theta_k} |k\rangle = \frac{1}{\sqrt{D}} \sum_{k=0}^{D-1} v_k |k\rangle$$

This encoding is isometric, preserving the orthogonality of the classical vector space, and is crucial for enabling the interference-based arithmetic operations described below.

**Quantum arithmetic operations** – The computational power of QHDC stems from the direct translation of the Multiply-Add-Permute (MAP) model into unitary operations:

- Binding: the binding operation, typically defined as element-wise multiplication ($u \otimes v$), is realized through the sequential application of diagonal phase oracles. Since the information is phase-encoded, the element-wise product of two vectors corresponds to the addition of their phases modulo $2\pi$ [15]. If $O_u$ and $O_v$ are diagonal unitaries encoding vectors $u$ and $v$ respectively, the bound state is prepared by the composition $U_{bind} = O_u O_v$. No ancillas are required.

- Bundling: the bundling operation combines multiple hypervectors into a single prototype (e.g., $s = u + v$). In the canonical QHDC framework, this is realized via an LCU. To prepare a state proportional to the sum of input unitaries $\Sigma U_i$, the LCU method employs a register of ancillary control qubits to create a physical superposition of the operators [21,26]. This probabilistic process is made deterministic through Oblivious Amplitude Amplification (OAA) [22,23]. While mathematically correct, the LCU+OAA protocol imposes a circuit depth that scales with the number of bundled vectors and requires extensive connectivity for the multi-controlled logic, presenting a significant bottleneck for NISQ implementation.

- Permutation: structural information is encoded via permutation, defined as a fixed cyclic shift of the vector components. Traditionally, in the quantum domain, a cyclic shift in the computational basis is equivalent to a linear phase shift in the Fourier basis. Consequently, the permutation operator $U_{perm}$ is implemented using the Quantum Fourier Transform (QFT) [27–30]. The sequence $U_{perm} = QFT^{\dagger} \cdot P_s \cdot QFT$, where $P_s$ is a diagonal phase gradient, induces a deterministic shift of the basis states without destroying the superposition. However, nested multi-controlled QFTs rapidly exceed the depth limits of modern hardware, which is the main reason why we proposed a hybrid quantum-classical approach with the first implementation of the QHDC framework [15].

The bundling and permutation operations represent the primary computational bottlenecks in early QHDC implementations, often exceeding the practical limits of NISQ hardware. Here, we introduce two substantial algorithmic improvements to these operations, drastically reducing circuit complexity while preserving high mathematical fidelity.

**Similarity metric** – Inference and retrieval in QHDC rely on calculating the similarity between a query hypervector and a set of class prototypes. Traditionally, estimating the similarity between two quantum-encoded vectors in QHDC relies on the Hadamard Test, which requires deep, multi-controlled unitary operations [31,32]. Here, we introduce a more efficient way of performing the similarity evaluation using a Compute-Uncompute (Inversion) test [33,34]. By sequentially computing the query state and then uncomputing the prototype state (applying its inverse), we measure the transition probability back to the all-zeros target state. This yields the squared magnitude of their inner product:

(Eq. 2)

$$Sim(u, v) = \left| \langle \psi_u | \psi_v \rangle \right|^2 = P(00...0)$$

Because this method completely avoids all controlled operations, it is substantially cheaper to transpile and execute compared to the Hadamard Test [35].

**Definition 1 – Quantum Hyperdimensional Computing (QHDC)**

A computational paradigm that establishes a structural isomorphism between the algebraic operations of VSA and the unitary transformations of quantum mechanics. By mapping holographic hypervectors to phase-encoded quantum states, QHDC enables the native execution of distributed, error-tolerant cognitive models on quantum hardware, serving as a foundational architecture for quantum neuromorphic intelligence.

## Symbolic Phase Accumulation (SPA) and Modulo Adders

To overcome the prohibitive circuit depth and ancilla requirements of the LCU-based bundling method, we introduce SPA. This architecture represents a shift from physical superposition to unitary synthesis. Instead of relying on a quantum adder to sum the states of distinct circuits, SPA defines a single target unitary $U_{bundle}$ that, upon application to the uniform superposition, directly prepares the phase-encoded state representing the algebraic sum of the input vectors.

**Intuition 1 – Reformulating bundling as a multiplicative process**

The genesis of the SPA architecture stems from a fundamental observation regarding the efficiency of quantum operators. In the phase-encoded domain, the binding operation is naturally efficient because it is realized via the application of diagonal unitaries, which is an inherently multiplicative process ($U_{bind} = U_A \cdot U_B$). Conversely, bundling is additive ($S = A + B$), a mathematical structure that maps poorly to the multiplicative nature of quantum gates, necessitating complex overhead like LCU to enforce linearity.

We address this impedance mismatch by expressing the additive goal of bundling through the multiplicative machinery of binding. Our insight is that the sum of two vectors can be re-interpreted as a specific target phase profile. By calculating the phase rotation required to transform the vacuum state into this target sum, we can synthesize a single diagonal operator that achieves the result.

Effectively, we perform bundling by binding: we construct the bundle state not by adding circuits, but by binding the system to a synthesized operator sequence that represents the accumulated phase information.

Similarly, to address the depth overhead imposed by the conventional QFT during vector permutation, we propose a fully digital cyclic shift utilizing a Modulo $2^N$ Quantum Adder [36,37]. By executing permutations using localized digital operations ($X$ and multi-controlled $X$ gates) [38] rather than continuous phase rotations in the frequency domain [29,30,39], we achieve exact cyclic sequencing with optimal $O(N)$ depth.

**Intuition 2 – Reframing permutation from analog rotation to digital addition**

The QFT-based permutation relies on a fundamental property of the Fourier transform: translating a spatial shift into a phase gradient in the frequency domain. While mathematically elegant, this approach effectively treats the hypervector as a continuous wave, requiring dense, nested controlled-phase rotations that rapidly exhaust the coherence times of near-term quantum processors.

We address this overhead by recognizing that permutation in a VSA is fundamentally a discrete operation, i.e., a cyclic shifting of discrete elements. Instead of transforming the entire state into the frequency domain to apply a continuous gradient, we can operate directly in the computational basis. By implementing a Modulo $2^N$ Quantum Adder, we achieve the exact same cyclic shift using strictly digital operations.

Effectively, we perform spatial sequencing by digital counting: rather than globally rotating the state in the Fourier basis, we increment the computational basis states directly, bypassing continuous phase transformations and achieving an optimal $O(N)$ depth.

Together, these two algorithmic and algebraic improvements systematically eliminate the primary computational bottlenecks of earlier QHDC implementation.

**Logical construction and the sandwich operator** – The bundling of $M$ hypervectors corresponds mathematically to the element-wise accumulation of their components. In our phase-encoded representation, each component is a complex phasor on the unit circle. The SPA architecture computes the target bundle state by symbolically summing these phasors for each dimension $k$.

For a set of input vectors $\left\{v^{(1)},..., v^{(M)}\right\}$, the target phase $\phi_k$ for the $k$-th computational basis state is determined by the argument of the sum of the individual vector components:

$$\text{(Eq. 3)} \quad \phi_k = arg\left(\sum_{m=1}^{M} e^{i\theta_k^{(m)}}\right)$$

Where $\theta_k^{(m)}$ is the phase corresponding to the $k$-th component of the $m$-th vector (0 or $\pi$). The resulting phase $\phi_k$ captures the majority vote or accumulated signal of the bundle. Crucially, this accumulation allows us to construct a single diagonal unitary operator $D_{syn}$ defined by these target phases:

$$\text{(Eq. 4)} \quad D_{syn} = diag\left(e^{i\Phi_0}, e^{i\Phi_1},..., e^{i\Phi_{D-1}}\right)$$

This synthesized operator $D_{syn}$ replaces the complex structure of LCU adders. When applied to the uniform superposition state $|+\rangle^{\otimes N}$, it directly prepares the bundled state.

Note that, if the vectors possess structural encodings (such as QFT-based permutations), the SPA logic readily accommodates them. In such cases, the diagonal phase injection is simply wrapped in the appropriate structural unitaries, but the core mechanism of phase accumulation remains invariant. More specifically, when input vectors are subject to structural permutations (as in sequence encoding), the phase injection must occur within the basis defined by that structure. We formalize this as a sandwich operator sequence. For a bundle of $M$ vectors, where the $m$-th vector is defined by a structural unitary $U_{struct}^{(m)}$ and a content oracle $D_{\phi}^{(m)}$, the logical bundling operator is defined as:

$$\text{(Eq. 5)} \quad U_{SPA} = \prod_{m=1}^{M}\left(U_{struct}^{(m)} \cdot D_{\phi}^{(m)} \cdot U_{struct}^{(m)\dagger}\right)$$

This formulation eliminates the need for the $\lceil log_2 M \rceil$ ancilla qubits required by LCU, as the accumulation occurs directly within the system register.

**Unitary synthesis and depth compression** – While the logical definition of $U_{SPA}$ implies a circuit depth that scales linearly with the bundle size $M$ (due to the sequential product of $M$ operators), the physical realization on NISQ hardware relies on exact unitary synthesis of the accumulated diagonal operator to decouple execution cost from the number of bundled vectors $M$.

Because the final operator $U_{SPA}$ acts on a fixed Hilbert space of dimension $D = 2^N$, it can be mathematically compressed into a single $D \times D$ unitary matrix, regardless of the number of constituent vectors $M$. By leveraging quantum compilation techniques (specifically KAK decomposition and unitary synthesis) [40–43], we transpile the logically deep sequence into an optimized physical circuit whose depth is bounded by the properties of the $N$-qubit group rather than the number of bundled items. This compression reduces the circuit depth from $O(M \cdot 2^N)$ to the synthesis limit of the hardware topology (typically $O(2^N)$ or $O(N^2)$ for small $N$) [44–46], enabling the execution of complex, multi-vector bundling operations that were previously intractable on noisy quantum processors.

In practice, the target diagonal is computed classically: we evaluate the composed operator sequence $U_{SPA}$ on the uniform superposition, a deterministic, ancilla-free state-vector evaluation, read off the accumulated phase of each of the $D$ computational basis states, and re-encode these phases as a single diagonal gate. The quantum processor therefore never executes the deep logical product (Equation 5); it executes only the compiled single-diagonal circuit. SPA is thus a hybrid construction in which accumulation is resolved on the classical compiler, and the quantum device is reserved for state preparation and the interference-based similarity measurement.

**Definition 2 – Symbolic Phase Accumulation Operator**

Let $V = \{U_1, \ldots, U_M\}$ be a set of input feature circuits defining a bundle. The Symbolic Phase Accumulation operator, $SPA(V)$, is defined as the unique diagonal unitary $D_{syn}$ such that the state $D_{syn}|+\rangle^{\otimes N}$ is isometric to the normalized algebraic sum of the phase-encoded states defined by $V$. This operator is characterized by deterministic execution (success probability $p = 1$) and requires zero ancillary qubits, achieving a circuit width of $N$.

## Protocol for algorithmic error mitigation

We integrate the SPA architecture into the supervised classification framework established in prior QHDC literature to construct a hardware-embedded learning loop. The objective is to validate the hypothesis that iterative model refinement, when executed directly on the quantum processor, functions as an intrinsic algorithmic error mitigation strategy.

**Intuition 3 – Hardware-embedded Learning as Noise Compensation**

Standard quantum error mitigation techniques (e.g. Zero-Noise Extrapolation) typically function as post-processing filters [47–51], attempting to mathematically reconstruct an ideal result from noisy measurements. Our protocol flips this paradigm: instead of attempting to “clean” the noise from the output, we optimize the input model to survive the noise.

By executing the retraining loop directly on the physical backend, the feedback signal received by the algorithm contains coupled information about both the data distribution and the hardware’s specific distortion profile (e.g., systematic readout bias, calibration drift) [52,53]. When the model updates a prototype to correct a misclassification, it is effectively learning to navigate the hardware’s error landscape. The resulting decision boundaries are not merely those that separate the classes in an abstract Hilbert space, but those that maximize separability through the specific noisy channel of the target device. In this sense, the hardware acts as a physical regularizer [54–56], and the retraining process implicitly solves for a model state that is robust to the device’s unique decoherence signature.

**Initial model construction** – The process begins with the standard one-shot training phase [15,57,58]. For a classification task with classes $C = \{c_1, ..., c_K\}$, a prototype state $|\psi_{c_k}\rangle$ is constructed for each class. Each training sample $x$ is encoded into a feature circuit $U_x$ using the phase-encoding and permutation operations described previously. The initial class prototype is formed by bundling the feature circuits of all samples belonging to that class using the SPA operator:

(Eq. 6)
$$U_{proto}^{(k)} = SPA(\{U_x: label(x) = c_k\})$$

This yields a set of baseline quantum classifiers trained on ideal logic.

**Iterative retraining loop** – To mitigate the impact of hardware noise (e.g., coherent gate errors, readout bias, and decoherence), we implement an iterative retraining protocol. This loop treats the noisy quantum backend not as an imperfect approximation of a simulator, but as the ground-truth environment in which the model must operate:

1. Inference: the current model prototypes are deployed to the Quantum Processing Unit (QPU). The training set is re-evaluated by classifying each sample $x$ against the prototypes using the Compute-Uncompute Test;

2. Error identification: we identify misclassified training samples where the measured similarity to the incorrect class $c_{wrong}$ exceeds the similarity to the correct class $c_{correct}$;

3. Model update: for each misclassified training sample $x$, the model is adjusted to suppress the signal of the incorrect class and enhance the signal of the correct class [59,60]. The classical definition of the bundle is updated:
   - Subtract the sample $x$ from the incorrect prototype bundle: $S_{wrong} = S_{wrong} \ominus x$
   - Add the sample $x$ to the correct prototype bundle: $S_{correct} = S_{correct} \oplus x$

4. Re-synthesis: the updated bundles are converted into new unitary operators. Rather than applying discrete phase-inversion gates for subtraction, our update mechanism extracts the exact accumulated phase angles of the misclassified sample’s circuit and scales them continuously. This scaling uses a population-adjusted learning rate (positive for the true class, negative for the incorrectly predicted class). These scaled phases are then composed into the existing prototype and re-compressed into a single diagonal operator using unitary synthesis, ensuring the circuit depth remains constant after every epoch.

This cycle repeats for a fixed number of few epochs or until convergence. By iteratively adjusting the composition of the prototypes based on feedback from the QPU, the model naturally shifts its decision boundaries to accommodate the specific distortion profile of the hardware, maximizing the empirical signal-to-noise ratio for the classification task.

**Conjecture 1 – Hardware-Embedded Regularization**

Let $\xi$ be the quantum channel describing the device’s *physical noise*, and $R_{\xi}(S)$ the empirical classification risk of a prototype set $S$ evaluated through $\xi$. We hypothesize that the update rule above performs stochastic descent on $R_{\xi}(S)$ [60]: because every update is driven by misclassifications measured through $\xi$, it adjusts prototypes along directions that improve separability under the device’s actual noise rather than in the ideal Hilbert space.

## Experimental setup and implementation

**Dataset and preprocessing –** We evaluate on the MNIST handwritten digit dataset restricted to the binary task of digit 3 versus digit 6 [61]. The standard training and test partitions are pooled, filtered to the two target classes, and labeled. Each image is rescaled to [0,1], downsampled by bilinear interpolation, and binarized at a 0.5 threshold; exact-duplicate images carrying both labels are removed. This yields 14,017 non-contradictory samples (6,976 of class 6, 7,141 of class 3) at every resolution tested. The main experiments use 8x8 images (64 features); the sweep additionally covers 4x4 (16 features), 16x16 (256 features), and 28x28 (784 features). The sample count and class balance are identical at every resolution.

**Encoding pipeline –** Each pixel value indexes one of two bipolar level hypervectors (levels=2, matching the binary task), generated from a fixed random seed. A pixel at position $f$ is positionally bound by the digital cyclic-shift permutation $p^f$ (Modulo-$2^N$ adder), and the resulting per-pixel circuits are combined with the SPA operator into a single sample circuit. The class prototype is the SPA bundle of all same-class sample circuits, compressed to one diagonal as described above.

**Model configuration –** The main experiments use hypervector dimensionality $D = 32$ ($N = \lceil log_2 D \rceil = 5$ qubits), 2 level vectors, bipolar encoding, and a fixed seed for reproducibility. The dimensionality sweep in the resource analysis covers $D \in \{8, 16, 32, 64, 128, 256, 512, 1024\}$.

**Evaluation protocol –** *Noise-free* and *noise-model* simulations use 10-fold cross-validation (shuffled, fixed random state). Because per-sample QPU cost precludes full cross-validation on hardware, quantum-hardware evaluations use a single fixed, class-balanced held-out test set of 200 samples (100 per class), with prototype fit (and, where applicable, retrained) on a disjoint training set of 1,000 samples; the split is fixed by seed so all hardware conditions are compared on identical samples. The single-run hardware baselines use 1,000 training samples. The three-arm retraining experiments, in simulation and on the device, use 200 training samples, because the per-update step scales inversely with class count and at 1,000 samples the stopping rule does not admit an update.

**Backend and shot budgets –** Ideal simulations use the Qiskit Aer state-vector simulator; noise-model simulations use an Aer simulator initialized from the target device’s calibration data [62,63]. Hardware experiments were executed on the IBM Quantum Heron r2 processor *ibm_cleveland*. Circuits are transpiled at optimization level 3 [62–64]. Shot budgets differ by protocol and are reported with each result: the cross-validation sweep uses 10,000 shots per circuit, the reduced-budget noise-model pass uses 4,096 shots, and the hardware runs 4,096 at D=8 and 10,000 at D=32.

**Baseline and error mitigation –** We compare five conditions: (i) ideal noise-free simulation; (ii) noise-model simulation from device calibration; (iii) one-shot hardware training (Epoch 0, unmitigated); (iv) hardware with readout-error mitigation only, using the M3 method [65]; and (v) out hardware-embedded iterative retraining. On hardware, sampling additionally uses dynamical decoupling (XpXm sequence) and gate twirling [66–69].

**Retraining hyperparameters –** The iterative protocol runs for up to 10 epochs with early stopping when the training error stops improving. Prototype updates use a population-adjusted learning rate (base rate 1.0, scaled by inverse class count; positive for the true class, negative for the wrongly predicted class), applied by extracting the misclassified sample’s accumulated phase angles, scaling them, composing them into the prototype, and re-compressing to a single diagonal so circuit depth is constant across epochs.

**Metrics –** We report weighted F1 (primary), macro F1, ROC-AUC computed from the decision margin, overall accuracy, and per-class confusion matrices [70]. The signal-to-noise analysis reports the separation between the marginal distribution of correctly and incorrectly classified samples.

**Resource-scaling analysis –** To compare SPA against the canonical LCU+OAA bundling, we synthesize class-prototype circuits [21,23] for bundle sizes $M \in \{2, 4, 8, 16, 32, 64, 128)$ at $D \in \{8, 16, 32\}$, applying the digital permutation to every constituent vector so the full structural cost is captured, and transpile each to the Heron basis at optimization level 3 (fixed transpiler seed), recording depth, two-qubit gate count, circuit width and ancilla count. Three constructions are measured: SPA as deployed (accumulation resolved classically, compiled to one diagonal), SPA as the uncompressed logical product of sandwich operators, and the LCU multiplexer with its index register. Depth is a compile-time property, so this comparison requires transpilation only, with no execution and no QPU time.

**Test of hardware-embedded retraining –** Because every sweep configuration fits and retrains on a noise-free simulator and introduces noise only at evaluation, none of them tests Conjecture 1. We, therefore, run a separate controlled experiment in which all arms share one fitted model, one training set and one held-out test set, and are evaluated under the identical device noise model, differing only in the channel through which retraining feedback is taken. Arm A applies no retraining. Arm B retrains through an ideal simulator, reproducing the sweep protocol. Arm C retrains through the noise model, so every misclassification driving an update is one the noisy channel actually produced. The decisive quantity is C-B, which isolates the contribution of closing the loop through the noise from the ordinary learning effect. The experiment runs at 8x8 inputs and $D \in \{8, 16, 32\}$, i.e., the hardware feasible regime, with 200 training samples, a 200-sample balanced test set, 2,048 shots, up to 8 retraining epochs, and ten random splits per dimensionality so the comparison is paired and reports dispersion. Substituting the calibrated noise model for the device costs no QPU time, which is what makes replication at this scale affordable.

**Device-level experiment –** The same design is then executed on *ibm_cleveland* with arms A and C only: arm C retrains through the processor, its training set re-evaluated on the device every epoch, and both arms are scored on the device on the same held-out samples, back-to-back, on the same pinned qubits. Six paired replicates were run (three random splits at each of D=16 and D=32) with 200 training samples, a 200-sample balanced test set, 4,096 shots, up to 6 epochs, the fused similarity oracle (38 routed two-qubit gates at D=32, 20 at D=16), dynamical decoupling, gate twirling, and M3 readout mitigation. The prediction for this protocol is obtained by running arms A and C through a noise model built from *ibm_cleveland*'s calibration (six replicates per dimensionality) before any QPU time is spent.

# RESULTS

We organize the results around three questions. First, does SPA actually remove the depth barrier that made prior QHDC bundling unexecutable, and what does it cost instead? Second, how does classification accuracy behave across the design space of hypervector dimensionality and input resolution, and where does noise erase it? Third, does hardware-embedded retraining measurably compensate for device noise? The answers are respectively: yes, by three to four orders of magnitude and with a measured rather than projected margin; accuracy saturates at modest dimensionality well inside the NISQ-viable regime; and yes, provided the retraining feedback passes through the noisy channel itself. Retraining against ideal logic improves the noise-free model and confers no robustness under noise. The same loop closed through a device-calibrated noise model recovers +0.044 AUC over 83 replicates, growing to +0.128 at D=32; closed through a real processor it recovers +0.112 AUC. The distinction between those two protocols is the substance of the paper’s central claim, and the subsections that follow build to it.

Simulation results come from a systematic sweep over image resolution $\in \{4x4, 8x8, 16x16, 28x28\}$ $\times$ dimensionality $D \in \{8, 16, 32, 64, 128, 256, 512, 1024\}$ $\times$ {with, without} retraining; 64 configurations, each evaluated noise-free and under a device-calibrated noise model, with transpiled circuit metrics recorded alongside every accuracy number.

## Resource efficiency: overcoming the depth barrier

We synthesized prototype circuits for bundle sizes $M \in \{2,..., 128\}$ under three constructions and transpiled each to the Heron basis $\{cz,\ sx,\ rx,\ x,\ id\}$ at optimization level 3: SPA as deployed (accumulation resolved classically, compiled to one diagonal), SPA executed as the uncompressed logical product of sandwich operators, and the LCU multiplexer with its index register, the construction SPA replaces. All three bundle identical inputs, each positionally permuted so the full structural cost is included (Table 1).

| M | SPA | | | | | LCU | | |
|---|---|---|---|---|---|---|---|---|
| | **Depth** | **2q** | **anc** | **Depth (uncompressed)** | **2q** | **Depth** | **2q** | **anc** |
| 2 | 45 | 12 | 0 | 233 | 64 | 1,379 | 382 | 1 |
| 4 | 35 | 12 | 0 | 577 | 154 | 8,140 | 2,063 | 2 |
| 8 | 55 | 14 | 0 | 1,126 | 306 | 32,790 | 10,230 | 3 |
| 16 | 52 | 14 | 0 | 2,224 | 610 | 131,019 | 36,536 | 4 |
| 32 | 49 | 14 | 0 | 4,472 | 1,220 | – | – | 5 |
| 64 | 55 | 14 | 0 | 8,871 | 2,424 | – | – | 6 |
| 128 | 55 | 14 | 0 | 17,752 | 4,864 | – | – | 7 |

**Table 1:** Measured bundling cost versus bundle size (D=16, N=4 system qubits; transpiled depth / two-qubit gates / ancillas). Dashes mark configurations whose transpilation was not attempted because the trend is already unambiguous.

The three constructions scale in three different ways, and the separation is not marginal. SPA as deployed is flat in M: 12-14 two-qubit gates and depth 35-55 whether it bundles two hypervectors or 128, with zero ancillas, because the circuit the device executes is a single diagonal on N qubits whose cost depends only on N. The uncompressed product grows linearly, at roughly 38 two-qubit gates per bundled vector. LCU grows linearly (382→2,063→10,230→36,536 two-qubit gates as M goes 2→4→8→16, close to a factor of four per doubling) because each additional oracle adds a multi-controlled preparation whose control count itself grows with $\lceil log2(M) \rceil$, and it needs an ancilla register on top.

At M=16, the ratio is 36,536 versus 14 two-qubit gates: SPA is cheaper than LCU by a factor of ~2,600, and the gap widens with every additional vector. The same pattern holds at the other dimensionalities we measured (Table 2).

| | M=2 | M=4 | M=8 | M=16 | M=32 | M=64 | M=128 |
|---|---|---|---|---|---|---|---|
| D=8 SPA deployed | 6 | 4 | 6 | 6 | 6 | 6 | 6 |
| D=8 SPA uncompressed | 18 | 41 | 83 | 163 | 318 | 644 | 1,299 |
| D=8 LCU | 130 | 714 | 3,778 | 12,416 | – | – | – |
| D=32 SPA deployed | 28 | 30 | 28 | 30 | 30 | 30 | 30 |
| D=32 SPA uncompressed | 166 | 408 | 872 | 1,749 | 3,482 | 6,976 | 13,922 |
| D=32 LCU | 895 | 5,257 | 27,656 | 91,784 | – | – | – |

**Table 2:** Bundling cost is independent of bundle size only under SPA. Transpiled two-qubit gate count against bundle size M for the constructions D=8 and D=32. SPA as deployed is flat in M; the uncompressed product grows linearly; LCU grows by roughly a factor of four per doubling of M. LCU was not transpiled beyond M=16.

This result should be read precisely. SPA does not make a deep quantum computation shallow; it removes the computation from the device. The accumulation is resolved by classical evaluation of the composed operator on the uniform superposition, and the processor executes only the compiled diagonal. SPA relocates bundling cost from quantum depth to classical preprocessing, and in doing so brings prototype preparation inside the coherence budget of current hardware.

## Circuit cost scales linearly with hypervector dimensionality

Compression makes bundling free in M, but it does not make the resulting circuit free. Exact synthesis of an arbitrary n-qubit diagonal unitary requires at least $2^n-1$ single-qubit rotations [44] and is achievable with $2^n-2$ two-qubit gates, which is asymptotically optimal [40,45,46]. The compute-uncompute similarity test contains two such diagonals, so its cost is $\sim 2(2^n-2)=2^{n+1}-4$ two-qubit gates, linear in D, exponential in qubit count. Our measurements reproduce this exactly (Table 3).

| D | Qubits N | Prototype depth | Prototype 2q | Query 2q | Compute-uncompute depth | Compute-uncompute 2q | Estimated fidelity |
|---|---|---|---|---|---|---|---|
| 8 | 3 | 24 | 6 | 6 | 46 | 12 | 0.92 |
| 16 | 4 | 54 | 14 | 12 | 93 | 26 | 0.83 |
| 32 | 5 | 122 | 30 | 30 | 210 | 60 | 0.66 |
| 64 | 6 | 257 | 62 | 62 | 483 | 124 | 0.42 |
| 128 | 7 | 550 | 126 | 126 | 1,049 | 252 | 0.17 |
| 256 | 8 | 1,106 | 254 | 254 | 2,145 | 508 | 0.028 |
| 512 | 9 | 2,273 | 510 | 510 | 4,414 | 1,020 | $7.7 \times 10^{-4}$ |
| 1024 | 10 | 4,570 | 1,022 | 1,022 | 8,970 | 2,044 | $5.8 \times 10^{-7}$ |

**Table 3:** Transpiled circuit cost versus hypervector dimensionality (8x8 inputs, Heron basis, optimization level 3, no coupling map; physical routing adds SWAPs on top). Fidelity is the illustrative product (1-0.007)^(2q) at a representative 0.7% two-qubit error rate, not a measurement.

The measured prototype two-qubit counts are exactly $2^n-2$ at every dimensionality, and the compute-uncompute counts are exactly twice that at every D except D=16, where transpilation cancels one gate pair (26 rather than 28). Synthesis of the diagonal, not compilation overhead, therefore sets the cost, and the achievable synthesis bound is attained rather than merely approached. Transpiled depth runs about twice the $2^{n+1}-3$ figure quoted for the alternating CNOT/Rz construction [44,46], as expected once the circuit is mapped to the $\{cz,\ sx,\ rx,\ x,\ id\}$ basis rather than counting CNOT+Rz pairs directly.

The fidelity column makes the operating envelope explicit: below roughly 30 two-qubit gates the circuit survives; past ~250 it does not. This places the NISQ-viable regime at D≤3-64 on present hardware.

## Classification accuracy saturates at modest dimensionality

In noise-free simulation the model performs well and, importantly for the resource argument, stops improving early. On 8x8 inputs with full 10-fold cross-validation over all 14,017 samples, ROC-AUC reaches 0.944 at D=32 without retraining and 0.955 with retraining; raising D by a further factor of eight moves it to 0.967-0.974, a gain of under 0.03 for a 30-fold increase in gate count (Tables 4 and 5).

| D | Quantum, no retraining | AUC | Quantum, retraining | AUC | Classical, matched D | Classical, D=10,000 |
|---|---|---|---|---|---|---|
| 8 | 0.7091±0.0092 | 0.794 | 0.7267±0.0079 | 0.812 | 0.7450±0.0198 | 0.9364±0.0066 |
| 16 | 0.7569±0.0082 | 0.850 | 0.7700±0.0054 | 0.863 | 0.7841±0.0280 | 0.9362±0.0062 |
| 32 | 0.8607±0.0094 | 0.944 | 0.8792±0.0085 | 0.955 | 0.8812±0.0127 | 0.9369±0.0059 |
| 64 | 0.8970±0.0064 | 0.967 | 0.9051±0.0064 | 0.972 | 0.9140±0.0081 | 0.9363±0.0067 |
| 128 | 0.8958±0.0091 | 0.967 | 0.8978±0.0101 | 0.972 | 0.9277±0.0078 | 0.9371±0.0056 |
| 256 | 0.9108±0.0075 | 0.975 | 0.9087±0.0084 | 0.974 | 0.9330±0.0069 | 0.9364±0.0054 |
| 512 | – | – | – | – | 0.9330±0.0074 | 0.9369±0.0063 |
| 1024 | – | – | – | – | 0.9356±0.0068 | 0.9370±0.0062 |

**Table 4:** Noise-free cross-validation accuracy at 8x8, the main experimental condition (10-fold CV over all 14,017 samples, 10,000 shots; mean accuracy ± standard deviation across folds and pooled ROC-AUC).

| D | 4x4 | 4x4 retrained | 16x16 | 16x16 retrained | 28x28 | 28x28 retrained |
|---|---|---|---|---|---|---|
| 8 | 0.7012±0.0108 (0.768) | 0.7031±0.0110 (0.774) | 0.7126±0.0074 (0.793) | 0.7461±0.0223 (0.830) | 0.4926±0.0126 (0.496) | 0.4921±0.0133 (0.495) |
| 16 | 0.7011±0.0112 (0.740) | 0.7028±0.0107 (0.772) | 0.6809±0.0119 (0.755) | 0.6809±0.0119 (0.755) | – | – |
| 32 | 0.7026±0.0107 (0.767) | 0.7026±0.0107 (0.767) | 0.7142±0.0081 (0.796) | 0.7142±0.0081 (0.796) | – | – |
| 64 | 0.6964±0.0108 (0.747) | 0.6964±0.0108 (0.747) | 0.6733±0.0111 (0.760) | – | – | – |
| 128 | 0.6992±0.0112 (0.759) | 0.6992±0.0112 (0.759) | – | – | – | – |
| 256 | 0.7013±0.0111 (0.755) | 0.6983±0.0080 (0.750) | – | – | – | – |
| 512 | 0.7012±0.0111 (0.766) | 0.7058±0.0004 (0.768) | – | – | – | – |
| 1024 | 0.7012±0.0111 (0.767) | – | – | – | – | – |

**Table 5:** Same measurement reported in Table 4 at the other input resolutions (quantum model; mean accuracy ± standard deviation across folds, pooled ROC-AUC in parentheses).

It is worth noting that, in the context of the 8x8 resolution, the AUC moves from 0.944 to 0.975 between D=32 and D=256, while the compute-uncompute circuit grows from 60 to 508 two-qubit gates. Additional dimensions buy representational redundancy, not capacity, exactly what classical HDC theory predicts once dimensionality suffices for quasi-orthogonality [1,11] on a two-class problem with 64 binary features. Second, 4x4 inputs plateau at ~0.70 accuracy regardless of D, all the way to D=1024, confirming that the limit there is input information, not hypervector capacity.

The classical HDC baseline on the identical folds put this in context. At 8x8 with matched dimensionality and levels, the classical model reaches 0.8812±0.0127 accuracy at D=32 (0.9195±0.0074 retrained) and 0.9140±0.0081 at D=64, while standard-practice classical HDC at D=10,000 reaches 0.9369±0.0059. The quantum model at D=32 (0.8607, 0.8792 retrained) is therefore competitive with matched-dimensionality classical HDC while holding the hypervector in 5 qubits, and remains below the D=10,000 classical reference.

## Where the quantum model does win: dimension efficiency at low feature count

The comparison reverses at the lowest input resolution. At 4x4 the quantum model reaches the task ceiling with three qubits (Table 6). Its accuracy is flat at ~0.70 from D=8 upward, already within 0.002 of the 0.7029 that classical HDC attains only at D=10,000. Classical HDC at the same D=8 reaches 0.6118 and requires D=32 before it closes to within 0.003 of its own ceiling. The quantum encoding therefore extracts the available information from 16 binary features at a dimensionality where the classical representation is still collision-limited, and it does so in log2(8)=3 qubits.

| D | Quantum accuracy | Classical accuracy | Δ accuracy | Quantum AUC | Classical AUC |
|---|---|---|---|---|---|
| 8 | 0.7012 | 0.6118 | +0.0893 | 0.7678 | 0.7533 |
| 16 | 0.7011 | 0.6227 | +0.0784 | 0.7402 | 0.7741 |
| 32 | 0.7026 | 0.6997 | +0.0030 | 0.7670 | 0.7677 |
| 64 | 0.6964 | 0.7019 | -0.0055 | 0.7470 | 0.7595 |
| 128 | 0.6992 | 0.7018 | -0.0026 | 0.7587 | 0.7689 |
| 256 | 0.7013 | 0.7029 | -0.0016 | 0.7554 | 0.7739 |
| 512 | 0.7012 | 0.7029 | -0.0017 | 0.7656 | 0.7740 |
| 1024 | 0.7012 | 0.7029 | -0.0017 | 0.7669 | 0.7747 |
| 10,000 | not reachable | 0.7029 | – | – | 0.7728 |

**Table 6:** Quantum versus classical HDC at 4x4 resolution (10-fold CV, no retraining). The task itself saturates at ~0.703 accuracy, the ceiling set by the D=10,000 classical model.

This is the one regime on our data where the quantum model outperforms its classical counterpart. The advantage is in dimension efficiency, not peak accuracy; both models converge to the same ~0.70 ceiling, and that ceiling is low because 4x4 inputs carry little information. The effect also disappears as resolution rises: at 8x8 the quantum model trails classical at every dimensionality (Table 4), and at 16x16 it trails substantially (-0.08 to -0.20 accuracy over D=8-64), where 256 features are compressed into a hypervector space that the classical model can simply enlarge and the quantum model cannot.

Read together, these tables give a clear message. The quantum model is competitive with, and at very low feature counts more dimension-efficient than, classical HDC at matched dimensionality. It is not competitive with classical HDC as practised, because practice uses D=10,000 and the quantum model cannot: that dimensionality requires $\sim 2 \times 10^4$ two-qubit gates. The gap to the classical ceiling widens with input dimensionality, precisely because the classical model answers more features by spending more dimensions, an option the depth budget forecloses.

The practical consequence is that the accuracy-optimal and hardware-feasible regions overlap. D=32 sits at the knee of the accuracy curve and at 60 two-qubit gates, near the edge of what the device can execute. We therefore concentrate hardware experiments at $D \leq 32$, and report $D \geq 128$ in reduced-budget simulation only, not because the model fails at high D (noiselessly it is the strongest) but because high D buys under 0.03 AUC while costing an exponential in qubit count, and because at 14,017 samples those folds require days each.

## Noise erases the signal in a predictable, monotonic way

Re-evaluating identical circuits under a noise model built from the device’s own calibration reproduces a substantial degradation whose magnitude tracks two-qubit gate count and nothing data-dependent (Table 7).

| D | Compute-uncompute 2q | Noise-free AUC | Noise-model AUC | Degradation |
| --- | --- | --- | --- | --- |
| 8 | 12 | 0.798 | 0.711 | -0.086 |
| 16 | 26 | 0.886 | 0.725 | -0.161 |
| 32 | 60 | 0.951 | 0.734 | -0.217 |
| 64 | 124 | 0.944 | 0.633 | -0.311 |
| 128 | 252 | 0.957 | 0.565 | -0.392 |
| 256 | 508 | 0.964 | 0.528 | -0.436 |
| 512 | 1,020 | 0.964 | 0.491 | -0.473 |
| 1024 | 2,044 | 0.959 | 0.483 | -0.476 |

**Table 7:** The noise frontier. 8x8 inputs, reduced-budget protocol: 1,000 training samples, 200-sample balanced test, 4,096 shots; identical circuits evaluated noise-free and under the *ibm_cleveland* noise model.

Degradation increases monotonically with two-qubit gate count across two orders of magnitude in circuit size (Figure 1), and by D=512 the noise-model AUC reaches 0.491, indistinguishable from chance. The relationship is the key diagnostic: the loss is decoherence acting on circuit depth, not an artifact of the encoding [12,71]. The same pattern holds at every resolution; at 4x4, where the noise-free ceiling is lower, degradation runs from -0.004 at D=8 to -0.307 at D=1024.

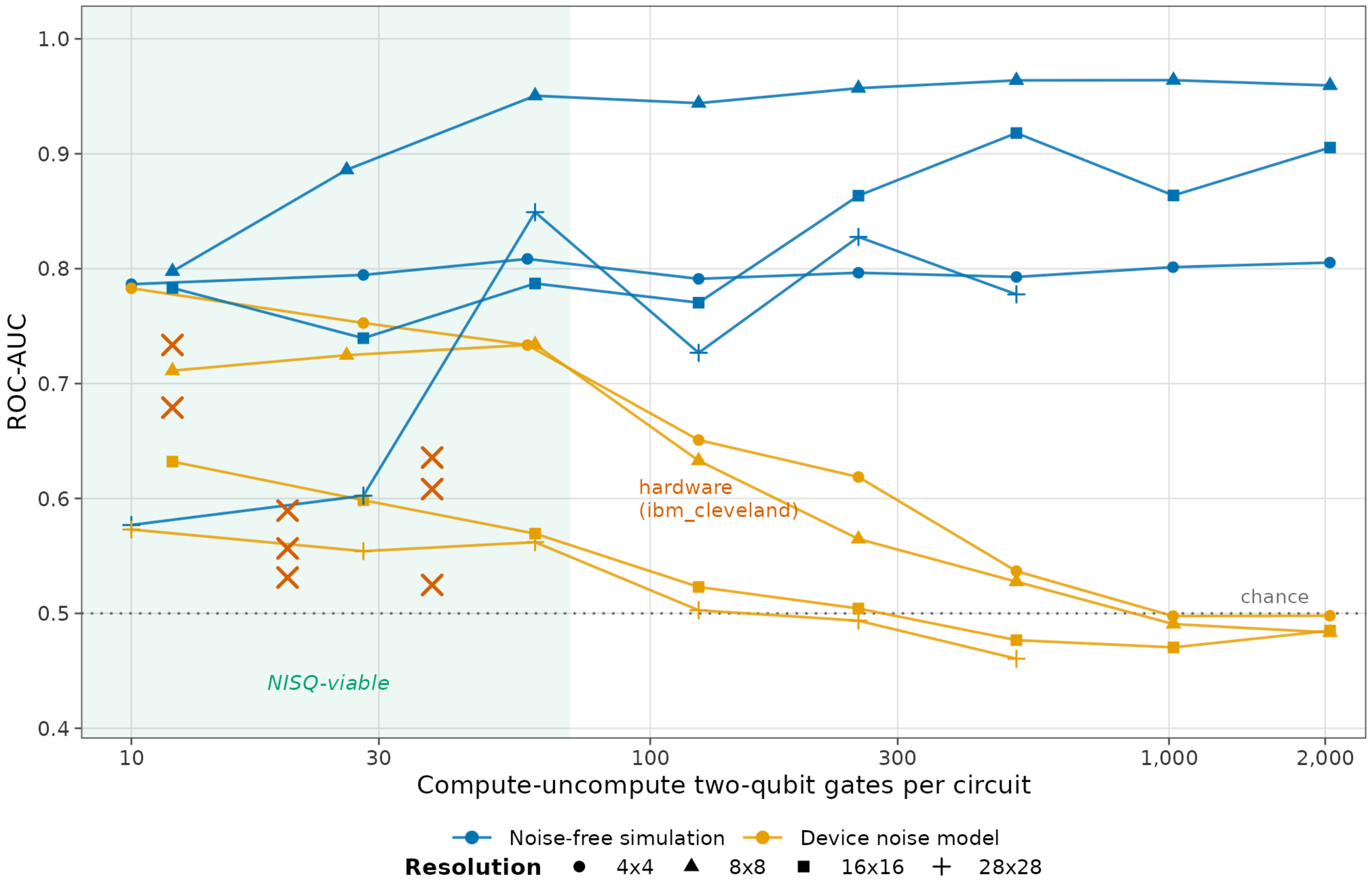

**Figure 1:** Accuracy loss tracks two-qubit gate count, not the data. ROC-AUC against compute-uncompute two-qubit gates for every configuration of the sweep, noise-free and under the device noise model, with hardware results overlaid (✕). Degradation is monotonic in gate count across two orders of magnitude; the NISQ-viable region is shaded. Hardware points fall below the noise model even at matched gate count.

### Single-run hardware execution: the noise floor and its variance

Under the single-run protocol (i.e., prototype fitted, and in one row retrained, in noise-free simulation, then evaluated once on *ibm_cleveland*, an IBM Quantum Heron processor) the device returns accuracies well below both the noise-free and the noise-model predictions, and close to chance.

| Configuration | Train n | Shots | Accuracy | Weighted F1 | Hardware AUC | Noise-model AUC | Noise-free AUC |
| --- | --- | --- | --- | --- | --- | --- | --- |
| D=8,<br>no retraining | 1,000 | 4,096 | 0.510 | 0.508 | 0.540 | 0.711 | 0.798 |
| D=8,<br>retrained | 1,000 | 4,096 | 0.540 | 0.540 | 0.551 | 0.711 | 0.798 |
| D=32,<br>no retraining | 13,817 | 10,000 | 0.545 | 0.544 | 0.585 | 0.734 | 0.951 |

**Table 8:** Single-run hardware results on *ibm_cleveland* (8x8 inputs, 200-sample class-balanced held-out test, 100 per class). Noise-free and noise-model columns are the matched reduced-budget simulations of the same configuration. The D=32 row used 13,817 training samples and 10,000 shots, the D=8 rows 1,000 samples and 4,096 shots.

The retrained D=8 model scores 0.551 against 0.540 un-retrained, a difference of +0.011 AUC. However, two facts make this uninterpretable as evidence for retraining. The retraining call did execute. At epoch 0, the fitted prototypes misclassified 289 of the 1,000 training samples, and for each of them the update rule composed the sample’s phase profile into the true-class prototype and out of the predicted-class prototype, so the prototypes were altered. Re-evaluated, the altered prototypes misclassified 289 samples again. The stopping rule retains an epoch only if it strictly reduces training error; equal error is treated as no improvement, so the rule discarded the altered prototypes and restored the copy it had saved before the update. The model returned to the driver, and therefore every circuit submitted to the device, was the fitted model. The two rows are identical circuits executed in two sessions about fifty minutes apart, and +0.011 is a direct measurement of the device’s run-to-run variability within a day. Consistent with that, the per-sample decision margins of the two runs are uncorrelated ($r=-0.03$) and the runs agree on 49% of individual predictions, i.e., chance. At ~18 routed two-qubit gates and 4,096 shots, no per-sample signal survives this device, only a weak class-level shift does, which is what a near-chance AUC measures.

Because the gap between hardware and its own noise model is substantial, we tested different hypotheses. All ablations use D=32 unless noted.

1. <u>Readout mitigation is not responsible</u> – Raw hardware counts with M3 disabled give accuracy 0.533 / AUC 0.594; with M3 applied, 0.567 / 0.628.

2. <u>The transpiler is not responsible</u> – Noise-free evaluation of the transpiled circuits yields accuracy 0.833 / AUC 0.902 at optimization level 1 and identically at level 3.

3. <u>The circuit, compression, and similarity estimator are not responsible</u> – Those same noise-free evaluations reproduce the expected accuracy, so phase encoding, diagonal compression, and the compute-uncompute test behave as specified. Substituting the device noise model into the identical pipeline reproduces the degradation (accuracy 0.650 / AUC 0.727 at ~57 two-qubit gates per circuit), placing the cause in the channel rather than the construction.

4. <u>Dynamical decoupling and gate twirling help, but do not close the gap</u> – At D=8 with ~18 routed two-qubit gates, the application of dynamical decoupling + gate twirling gives accuracy 0.650 / AUC 0.665 against 0.560 / 0.648 without, in the same session. The loss is therefore not dominated by idle-qubit dephasing or coherent error alone.

What remains is circuit depth combined with a device that underperforms its own Markovian noise model (crosstalk, drift, SPAM and layout assignment are not captured by calibration-derived models [52,53,71–86]). The residual is substantial: at D=8 the noise model predicts AUC 0.745 under the matched diagnostic protocol while the device returns 0.540.

We also measure substantial run-to-run variance. Independent D=8 executions of nominally identical configurations return AUC 0.540, 0.551, 0.648, and 0.665 (the first two being the identical-circuit pair just described) a spread of 0.125 across sessions differing only in calibration state, qubit layout and error-suppressing settings [52,76].

## Retraining through the noisy channel recovers accuracy that retraining against ideal logic cannot

This work’s central hypothesis is that a training loop closed through the noisy device acts as intrinsic error mitigation [54,55]. The sweep lets us test the weaker version of that claim directly, and it fails.

Across the 28 configurations where retrained and non-retrained runs are both available, retraining performed on an ideal simulator improves noise-free AUC by +0.0166 on average (up to +0.150) but changes noise-model AUC by +0.0019, indistinguishable from zero. Retraining altered the model at all in only 11 of the 28 (elsewhere early stopping triggered at epoch 0 or 1 and the fitted prototypes were returned unchanged); among those 11 the mean noise-free gain is +0.0422 against +0.0048 under noise, and the direction is inconsistent; five improved under noise, six degraded (Table 9).

| Resolution | D | Δ noise-free AUC | Δ noise-model AUC |
| --- | --- | --- | --- |
| 4x4 | 8 | +0.0146 | -0.0010 |
| 8x8 | 16 | -0.0217 | -0.0262 |
| 8x8 | 32 | +0.0036 | -0.0013 |
| 16x16 | 8 | +0.0627 | +0.0244 |
| 16x16 | 64 | +0.0756 | +0.0185 |
| 16x16 | 128 | +0.0452 | +0.0089 |
| 16x16 | 512 | +0.0186 | -0.0017 |
| 16x16 | 1024 | +0.0109 | -0.0077 |
| 28x28 | 16 | +0.0005 | -0.0017 |
| 28x28 | 32 | +0.1038 | +0.0210 |
| 28x28 | 64 | +0.1504 | +0.0195 |
| Mean, these 11 | – | +0.0422 | +0.0048 |
| Mean, all 28 pairs | – | +0.0166 | +0.0019 |

**Table 9:** Retraining benefit, *noise-free* versus *under noise* (all 11 configurations in which retraining changed the model; reduced-budget protocol, identical circuits evaluated through both channels).

The pattern is consistent: whatever separability retraining gains in the noise-free model, roughly 90% of it is lost when the model is read out through the channel. Nothing in the update rule is preserved preferentially by the noisy evaluation, which is what one would expect if the gains were noise-robust.

This is a negative result for the protocol as run, but it is not a test of Conjecture 1, and the distinction is the substance of the matter. In every experiment above, the model was fitted and retrained on a noise-free simulator and only evaluated under noise. The loop was never closed through the noisy channel, so the mechanism the conjecture proposes (that misclassifications measured through the device steer prototypes toward separability under that device’s actual error profile) was never engaged so far. What Table 9 establishes is the correct null hypothesis: retraining against ideal logic confers no noise robustness, and any benefit claimed for hardware-embedded retraining must be measured against this baseline, not against the un-retrained model.

We therefore ran the controlled experiment that does engage the mechanism. All arms share one fitted model, one training set and one held-out test set, and are evaluated under the identical noise model; they differ only in the channel through which retraining feedback is taken: Arm A, no retraining (baseline); Arm B, retraining through an ideal simulator (the protocol of Table 9); and Arm C, retraining through the device noise model (Conjecture 1 as stated).

The comparison that decides the conjecture is C-A: whether closing the loop through the noise improves on not retraining at all. C-B additionally isolates the contribution of the channel from the ordinary learning effect. Because the noise model substitutes for the device, the experiment costs no QPU time, which is what makes replication affordable. Results are reported in Table 10.

| Stratum | n | Mean C-A | s.d. | t | Mean C-B | C acted | Improved when it acted |
| --- | --- | --- | --- | --- | --- | --- | --- |
| All replicates | 83 | +0.0442 | 0.0495 | 8.13 | +0.0414 | 57/83 | 53/57 ($p<0.0001$) |
| D=8 | 63 | +0.0269 | 0.0326 | 6.43 | +0.0267 | 38/63 | 35/38 ($p<0.0001$) |
| D=16 | 10 | +0.0592 | 0.0487 | 3.84 | +0.0503 | 9/10 | 8/9 ($p<020$) |
| D=32 | 10 | +0.1280 | 0.0503 | 8.05 | +0.1146 | 10/10 | 10/10 ($p<0.001$) |
| 80 training samples | 15 | +0.0346 | 0.0372 | 3.60 | +0.0319 | 9/15 | 9/9 ($p<0.002$) |
| 200 training samples | 58 | +0.0487 | 0.0545 | 6.75 | +0.0455 | 43/58 | 39/43 ($p<0.0001$) |
| 400 training samples | 10 | +0.0237 | 0.0289 | 2.46 | +0.0230 | 4/10 | 4/4 |

**Table 10:** Three-arm experiment, aggregate over 83 replicates (8x8 inputs; ROC-AUC under the device noise model). C-A is the quantity that decides Conjecture 1.

Conjecture 1 is supported in simulation. Retraining through the noisy channel improves held-out AUC by +0.044 on average across 83 replicates ($t=8.13$). On the 57 occasions when arm C’s stopping rule admitted an update, help-out AUC improved on 53 (one-sided sign test, $p<0.0001$). The contrast with arm B is the substance of the claim: the same update rule, the same epoch budget, the same fitted model, differing only in whether the feedback passed through the device’s error profile, yields +0.044 through the noisy channel and +0.0016 through ideal logic. What makes retraining an error-mitigation strategy is not the retraining: it is the channel the retraining looks through (Figure 2).

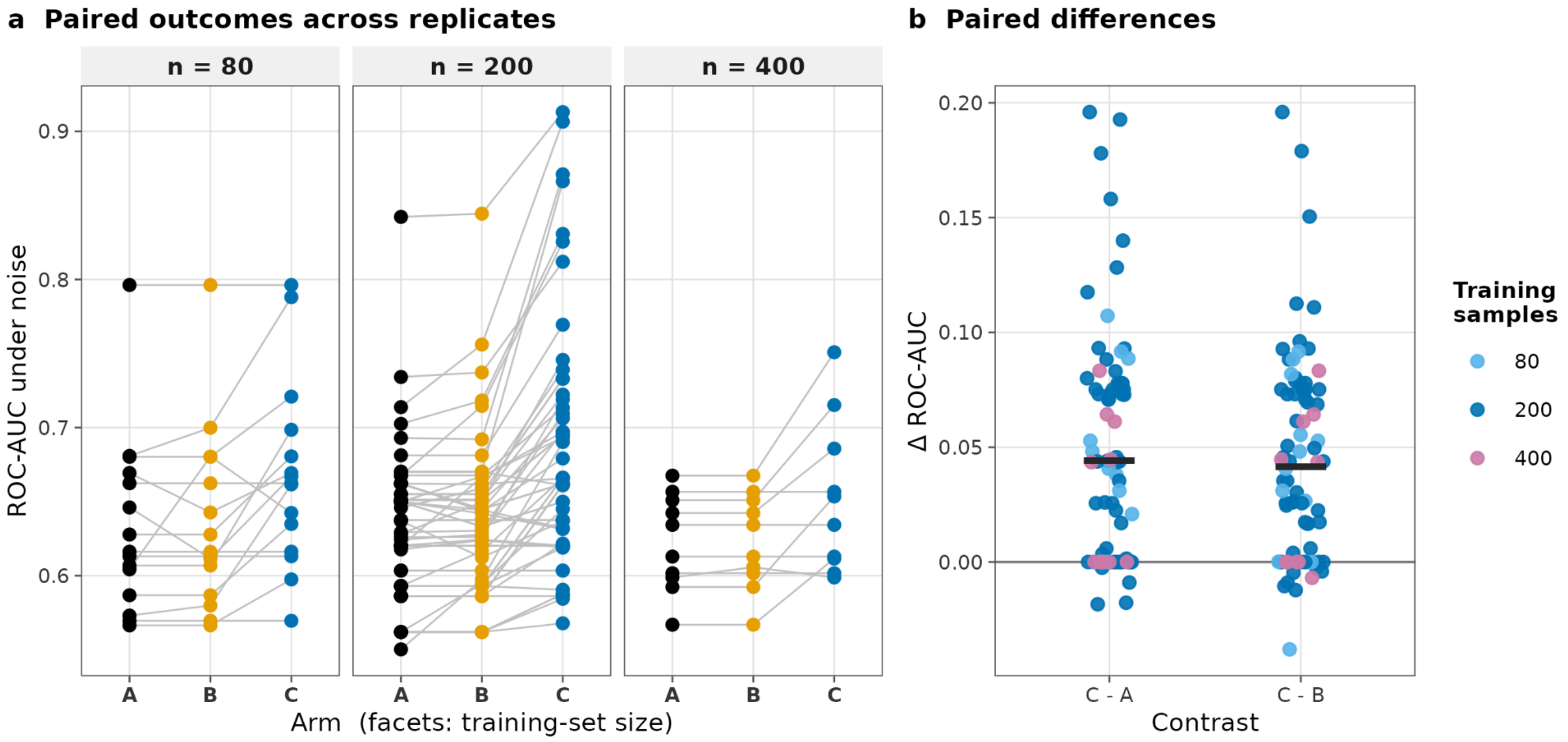

**Figure 2:** Retraining through the noisy channel improves held-out accuracy under noise. <u>Panel A</u> – Paired outcomes for arms A (no retraining), B (retraining through an ideal simulator), and C (retraining through the device noise model) across replicates, faceted by training-set size. All arms share one fitted model and one held-out-test set, and are scored under the same noise model. <u>Panel B</u> – Paired differences. Flat pairs in Panel A are replicates where early stopping reverted the update, leaving the arm identical to the baseline; these are included in the means, so the reported effect is not conditioned on retention.

The effect scales with dimensionality, and at $D=32$ it becomes large enough to measure on hardware (Figure 3). C-A rises from +0.029 at $D=8$ through +0.059 at $D=16$ to +0.128 at $D=32$ ($n=10$, $t=8.05$), where the stopping rule admitted an update in every replicate and every one improved held-out AUC. The scaling is mechanically sensible: $D=32$ circuits carry ~60 two-qubit gates against ~12 at $D=8$, so there is five times as much noise for a channel-aware update to compensate, and correspondingly more to gain from compensating it. The corollary is that the mitigation strategy becomes more valuable exactly as the circuits become harder to run.

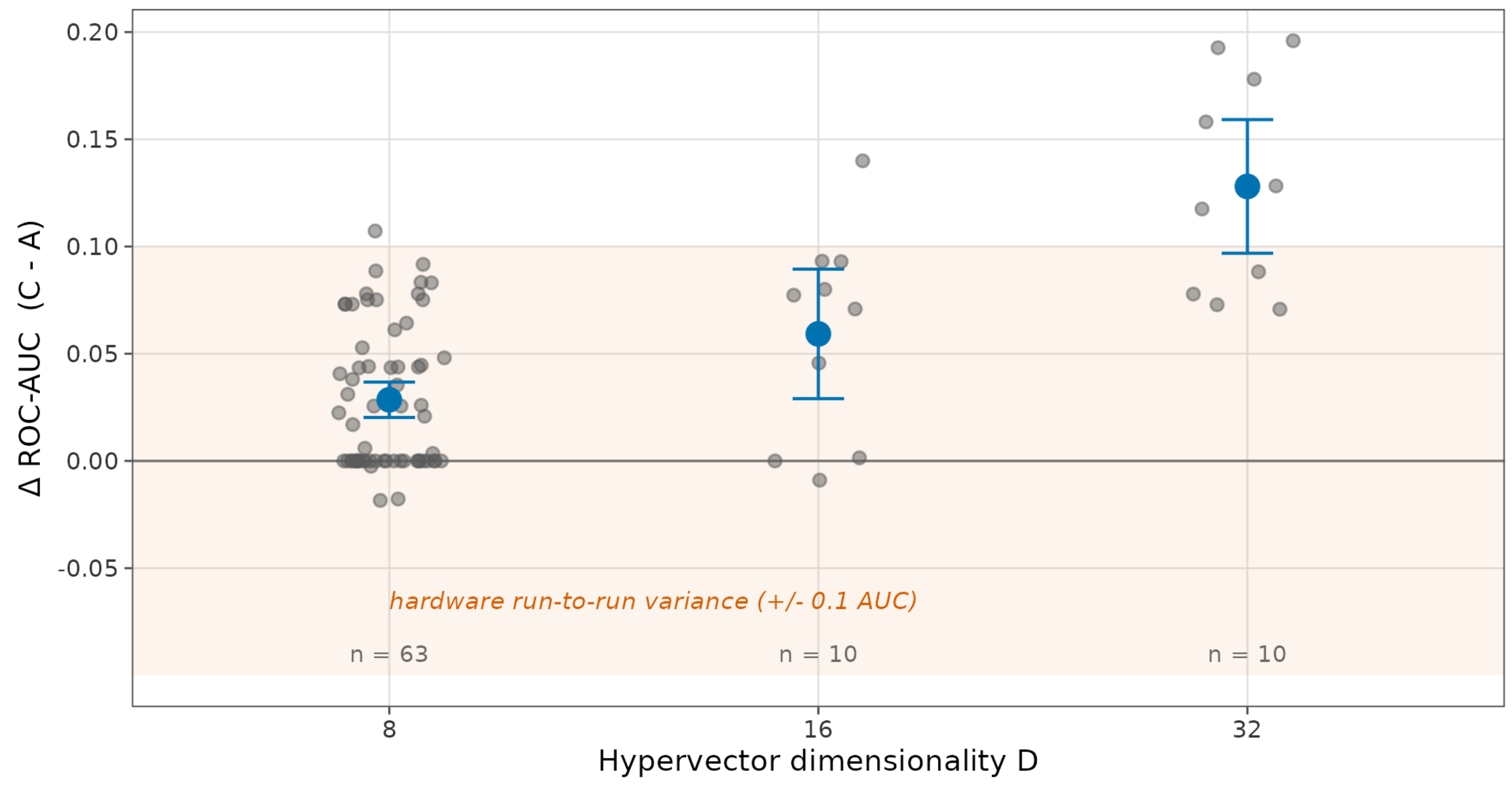

**Figure 3:** The mitigation effect grows with dimensionality. C-A by hypervector dimensionality; grey points are individual replicates, blue markers are stratum means with 95% confidence intervals. The shaded band shows the ±0.1 AUC spread measured between independent *ibm_cleveland* sessions, included for scale. Note that it is not the threshold the paired effect must clear: arm A and C execute within one context, so the across-session component largely cancels and the relevant noise is the smaller within-pair variability. The band indicates what single, unpaired hardware runs cannot resolve.

## Retraining through a physical QPU recovers half of the accuracy its noise removes

The simulation results above make two testable predictions about a QPU. First, that at 1,000 training samples the stopping rule cannot retain an update, which is why the single-run hardware protocol of Table 8 showed nothing. Second, that with a training set small enough for the stopping rule to admit updates, and a circuit shallow enough for the device to retain signal, retraining through the device should recover a substantial fraction of the accuracy that noise removes. We tested both on *ibm_cleveland* with two changes to how the circuits are compiled that alter nothing about what is measured: the query and prototype diagonals of the compute-uncompute test are fused into a single diagonal (their product is itself diagonal) [45], which halves the two-qubit gate count the device must survive (38 CZ at $D=32$ and 20 at $D=16$ after routing) and every circuit in both arms is pinned to one transpiler-selected set of physical qubits [63,64], so the comparison is paired on identical hardware. Results are shown in Table 11 and Figure 4 below.

| D | Seed | Arm A no retraining | Arm C retrained on device | C-A (AUC) | Δ accuracy | Epochs retained | Training-error trajectory through the device |
| --- | --- | --- | --- | --- | --- | --- | --- |
| 32 | 0 | 0.525 | 0.711 | +0.186 | +0.120 | 3 | 0.475→0.395→0.390→0.430 |
| 32 | 1 | 0.608 | 0.594 | -0.014 | +0.020 | 0 (reverted) | 0.370→0.450 |
| 32 | 2 | 0.636 | 0.771 | +0.136 | +0.135 | 4 | 0.465→0.340→0.280→0.230→0.270 |
| 16 | 0 | 0.589 | 0.609 | +0.020 | +0.020 | 0 (reverted) | 0.465→0.505 |
| 16 | 1 | 0.531 | 0.715 | +0.184 | +0.140 | 6 | 0.510→0.440→0.390→0.385→0.360 |
| | | | | | | | →0.305→0.305 |
| 16 | 2 | 0.557 | 0.720 | +0.164 | +0.150 | 3 | 0.395→0.390→0.320→0.340 |

**Table 11:** Hardware three-arm experiment on *ibm_cleveland* (8x8 inputs, 200 training samples, 200-sample balanced held-out test, 4,096 shots, fused oracle, arms A and C executed back-to-back on the same pinned qubits).

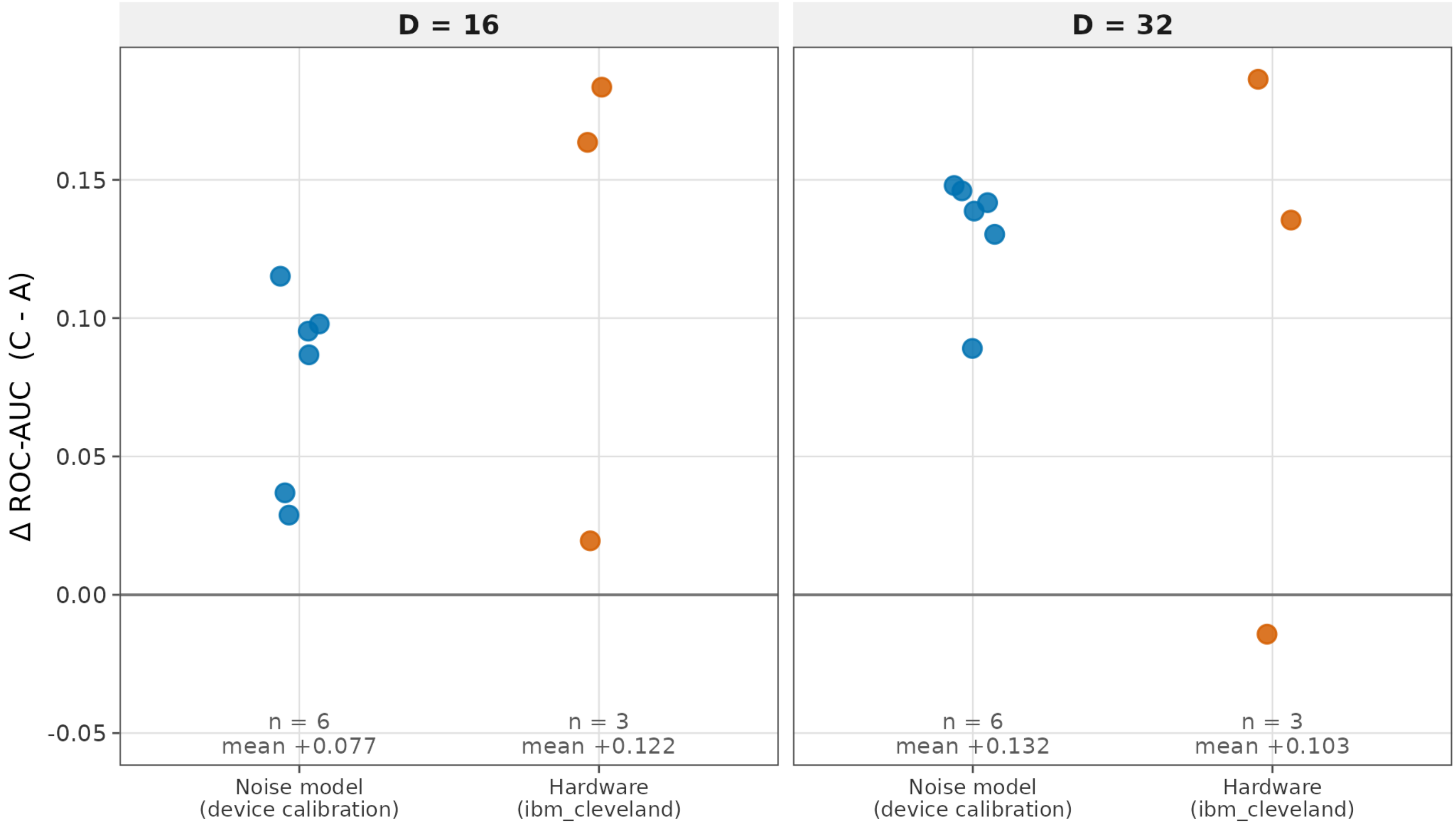

**Figure 4:** Retraining through the device recovers most of the simulated gain. C-A (retraining through the noisy channel versus no retraining) for the fused protocol at D=16 and D=32: the noise-model prediction under *ibm_cleveland*'s own calibration (six replicates per dimensionality) beside the paired hardware replicates on *ibm_cleveland* (three per dimensionality). Bars mark means. Each hardware point is one A/C pair executed back-to-back on the same pinned qubits. The single negative point is the replicate whose update early stopping reverted (the same prototype measured twice) and therefore estimates within-session measurement noise.

**Retraining through the device recovers accuracy that the device’s noise removed –** Across six paired replicates, closing the retraining loop through *ibm_cleveland* improves held-out ROC-AUCby +0.112 on average (paired $t=3.14$, $p=0.026$) and accuracy by +0.098, with five of six replicates positive. The loop engaged in every replicate. Where it ran for several epochs, training error measured through the device descended steadily (0.465→0.230 over four epochs at D=32, 0.510→0.305 over six at D=16) which is direct evidence that the updates are tracking the device’s actual error profile rather than noise. The retrained models reach 0.71-0.77 AUC at D=32 from baselines of 0.52-0.64. The same 200-sample model scores 0.89 AUC noise-free, so the device recovers roughly half of the gap that its noise opens.

The device reproduces the noise model’s prediction to within its own resolution. Under a noise model built from *ibm_cleveland’*s calibration, the same fused protocol predicts C-A=+0.132 at D=32 and +0.077 at D=16 (six replicates each, all positive); the hardware gives +0.103 and +0.122. Given the noise model systematically flatters the device on absolute accuracy, agreement on the differential effect to this degree is itself informative [79,82,87]: the mechanism does not depend on the model being accurate, only on the feedback reflecting the channel.

For what concerns the single negative replicate, at D=32, seed 1, the first epoch raised training error (0.370→0.450) and early stopping restored the fitted prototypes, so arms A and C evaluated identical circuits in two separate executions. Their difference, -0.014, is therefore a direct measurement of within-session run-to-run noise on this device, an order of magnitude below the mean effect, and the quantity a paired design must exceed (Figure 3). It also confirms the earlier finding that stopping on training error occasionally reverts a useful update: this replicate had the highest baseline of the six, leaving least for the rule to improve.

This is the experiment the earlier hardware runs could not have performed. Those runs used 1,000 training samples and unfused circuits of ~79 two-qubit gates on *ibm_cleveland*; the stopping rule discarded the only update attempted, and a single unfused replicate at 200 samples on that QPU gave +0.020 from a near-chance baseline. Halving the gate count moved the baseline off the noise floor, and the small training set let the stopping rule admit updates; both were prerequisites identified in simulation before the device was used.

**Larger training sets suppress the loop rather than the benefit –** At 400 training samples, arm C’s stopping rule admitted an update in only 4 of 9 replicates, against 42 of 57 at 200, and the mean effect falls to +0.024 chiefly because most replicates contribute an exact zero. Per-update magnitude scales as the learning rate over the number of classes, so a larger training set both shrinks each update and raises the baseline it must beat. This is the mechanism behind the otherwise puzzling hardware result: the single-run hardware protocol used 1,000 training samples, its one retraining epoch left training error unchanged at 0.289, and the stopping rule discarded the update. That protocol therefore sat in the regime where this method cannot demonstrate an effect, at the dimensionality where the effect is smallest.

Three further properties of the protocol, established in simulation and reported in Supplementary Note 1, bear on how it should be operated. The mitigation effect requires large update steps: reducing the learning rate from 1.0 to 0.25 to 0.05 reduces it from +0.049 to +0.014 to nothing, because the update rule moves prototypes toward separability under the channel rather than minimizing training error, and small steps produce a model closer to the noise-free optimum and no better adapted to the device. Early stopping on training error is therefore counterproductive (with every other factor fixed, disabling it raises the effect from +0.030 to +0.049) and the criterion is in any case unreliable, since reading an identical model through the noisy channel shifts its apparent training error by roughly twice the per-epoch change the rule acts on (Supplementary Figure S1).

## CONCLUSIONS

This work demonstrates that QHDC can transcend the prohibitive circuit depth requirements of early implementations to become a highly practical, executable architecture on NISQ devices. The cornerstone of this transition is SPA, which fundamentally reforms how hypervector bundling (element-wise addition) is achieved. Prior frameworks relied on the LCU, treating bundling as an additive operation executed directly by the quantum processor, which incurred multi-controlled logic and ancillary overhead scaling linearly with the bundle size (M). SPA, conversely, resolves the accumulated phase profile classically and compiles it into a single diagonal unitary operator. This decoupling renders the quantum bundling circuit depth entirely independent of M. For a bundle of 16 vectors, SPA requires only 12 to 14 two-qubit gates and zero ancillas, effectively replacing an LCU multiplexer that demanded over 36,000 two-qubit gates. Together with a fully digital modulo-$2^N$ permutation mechanism that eliminates the QFT and a compute-uncompute similarity test that avoids all controlled operations, SPA successfully brings the entirety of QHDC prototype construction within the strict coherence budgets of modern superconducting hardware.

However, this architectural optimization necessitates a transparent re-evaluation of QHDC’s resource scaling and its inherent trade-offs. While the framework achieves exponential state-space compression by storing a D-dimensional hypervectors in $\lceil log_2 D \rceil$ qubits, exact synthesis of the resulting arbitrary diagonal unitaries incurs an $O(D)$ cost in two-qubit gates [44,45,88]. Our transpilation measurements confirm this asymptotically optimal bound, demonstrating that on gate-based hardware, the exponential advantage in qubit width is fundamentally repaid as linear growth in circuit depth. Despite this structural ceiling, our empirical characterization proves it is not a prohibitive barrier for near-term applications. For the targeted classification task, model accuracy saturates rapidly, reaching a ROC-AUC of 0.944 (0.955 with retraining) at a modest dimensionality of D=32. Expanding the dimensionality to D=256 yields negligible gains of less than 0.03 AUC, while ballooning the compute-uncompute circuit from 60 to 508 two-qubit gates. Thus, the accuracy-optimal and hardware-feasible regimes perfectly coincide between D=8 and D=32, establishing a highly pragmatic operating envelope for current NISQ implementations.

By compressing the QHDC architecture into this executable envelope, we successfully validated hardware-embedded iterative retraining as a powerful, intrinsic algorithmic error mitigation strategy. We hypothesized that a model trained dynamically through a noisy physical channel would optimize its decision boundaries to survive that specific hardware’s error profile, rather than merely attempting to mathematically reconstruct an ideal result post-hoc. The empirical evidence confirms this. Retraining against an ideal, noise-free simulator improved baseline accuracy but conferred no measurable robustness [54] when the model was subsequently evaluated under noise (yielding an average benefit of just +0.0019 AUC across 28 configurations). In stark contrast, closing the training loop through the noisy channel produced a robust mitigating effect. Across 83 simulated replicates, retraining through the device noise model improved held-out AUC by 0.044 on average, growing to +0.128 at D=32. On physical hardware, utilizing a fused similarity oracle on the *ibm_cleveland* QPU, six paired replicates yielded a +0.112 improvement in held-out ROC-AUC and a +0.098 gain in overall accuracy. This demonstrates that the device successfully recovered approximately half of the accuracy initially lost to its own hardware decoherence. The experiments further reveal that this mitigation requires large, aggressive update steps, and that traditional early-stopping criteria based on training error are counterproductive, as the model frequency increases apparent training error while genuinely improving held-out accuracy through the channel.

Several limitations bound the current scope of these findings. First, our evaluations are constrained to a binary MNIST 3-versus-6 classification task at a reduced resolution. The optimal dimensionality of D=32 is task-dependent and should not be interpreted as a universal constant for more complex, multi-class datasets. Second, the prohibitive per-sample cost of QPU execution necessitated the use of a single, fixed 200-sample test split for hardware evaluation, introducing sampling uncertainty absent in our 10-fold simulated cross-validation. Third, our hardware demonstrations rely on six paired replicates on a single QPU, limiting cross-device benchmarking. Finally, we note that calibration-derived Markovian noise models consistently overestimated absolute hardware performance, failing to capture complex physical errors like crosstalk and temporal drift [49,51–53,73,75,79,81–83,89], underscoring the necessity of our direct hardware-in-the-loop retraining protocol.

These limitations naturally define the trajectory of future work. The most consequential open problem identified by this research is the $O(D)$ circuit depth ceiling imposed by arbitrary diagonal unitary synthesis. Escaping this ceiling will require the development of structured phase profiles or restricted encoding families that admit sub-exponential synthesis [45,46]. Furthermore, while SPA makes model construction and inference currently executable, it remains a hybrid approach where accumulation is resolved classically before state preparation. Future advances in quantum coherence and error rates may eventually allow the full pipeline (encoding→permutation→bundling→similarity) to be executed incrementally and entirely on-chip as originally theorized [15]. Until then, this work establishes a vital milestone: quantum VSAs are functionally executable today, and their capacity to dynamically learn and compensate for the unique physical errors of their host hardware charts a highly promising, pragmatic path forward for quantum neuromorphic intelligence.

# ADDITIONAL INFORMATION

## Abbreviations

2q – Two-qubit (gate)
anc – Ancilla / Ancillary (qubit)
AUC – Area Under the Curve
CNOT – Controlled-NOT (gate)
CV – Cross-Validation
CZ (cz) – Controlled-Z (gate)
F1 – F1-score (harmonic mean of precision and recall)
HDC – Hyperdimensional Computing
id – Identity (gate)
KAK – Cartan’s KAK (decomposition)
LCU – Linear Combination of Unitaries
lr – Learning rate
M3 – Matrix-free Measurement Mitigation
MAP – Multiply-Add-Permute
NISQ – Noisy Intermediate-Scale Quantum
OAA – Oblivious Amplitude Amplification
QFT – Quantum Fourier Transform
QHDC – Quantum Hyperdimensional Computing
QPU – Quantum Processing Unit
ROC-AUC – Receiver Operating Characteristic – Area Under the Curve
rx / Rz – Rotation-X / Rotation-Z (gate)
s.d. – Standard deviation
SPA – Symbolic Phase Accumulation
SPAM – State Preparation and Measurement
SWAP – Swap (gate)
sx – Square-root of X (gate)
VSA – Vector-Symbolic Architecture(s)
X (x) – Pauli-X (gate)
XpXm – Dynamical decoupling pulse sequence

## Availability

The *hdlib* 2.1 Python package [90,91] is distributed through the Python Package Index (*pip install hdlib>=2.1.0*) and the Conda package manager (*conda install hdlib>=2.1.0 -c conda-forge*), while its code is open-source and it is available in GitHub at https://github.com/cumbof/hdlib under the MIT license.

The quantum implementations presented here rely on IBM’s Qiskit framework. The necessary packages are direct dependencies of *hdlib*, thus, they are automatically retrieved while installing *hdlib*.

The source code for the supervised classification experiments presented here is provided within the *hdlib* package’s examples on GitHub at https://github.com/cumbof/hdlib/tree/main/examples.

## Author Contribution

FC conceived the research, designed the algorithmic framework, implemented the software in hdlib, executed the simulations and quantum hardware experiments, analyzed the results, and wrote the manuscript. VP contributed to the theoretical formulation and assisted with the execution of the simulations. BR, JJ, AKMM, and SA contributed to methodology refinement and critical analysis of the experimental results. DB supervised the research and provided guidance throughout the whole study. All authors read, revised, and approved the final manuscript.

## Conflict of Interests

Authors have no conflicts to disclose.

## Acknowledgments

The authors would like to acknowledge the use of a Large Language Model (Google’s Gemini 3 Pro and Nano Banana Pro) for its assistance in rephrasing sentences and improving the overall clarity of the manuscript’s prose. All scientific ideas, mathematical formulations, the algorithmic framework, and software implementations presented in this work are the exclusive product of the authors’ experience and expertise.

## SUPPLEMENTARY NOTE 1

The mitigation effect requires large update steps and is not captured by training error

To separate the contribution of the update magnitude from that of the stopping rule, we ran a dedicated sweep over the learning rate with early stopping disabled, so that the full epoch budget executes and the complete trajectory is recorded rather than reverted (Table S1).

| Condition | n | Mean C-A | t | C acted | Improved |
| --- | --- | --- | --- | --- | --- |
| lr=0.05 (no early stopping) | 6 | -0.0018 | -0.53 | 4/6 | 2/4 |
| lr=0.25 (no early stopping) | 6 | +0.0137 | 1.71 | 5/6 | 4/5 |
| lr=1.00 (no early stopping) | 5 | +0.0487 | 3.36 | 4/6 | 4/4 |
| lr=1.00 (early stopping on) | 20 | +0.0296 | 3.90 | 10/20 | 10/10 |
| lr=1.0 (early stopping off) | 5 | +0.0487 | 3.36 | 4/6 | 4/4 |

**Table S1:** Learning rate and early stopping, disentangled (8x8, D=8, 200 training samples).

Two conclusions follow:

1. The mitigation effect requires large steps: Reducing the learning rate monotonically removes it (+0.049 at lr=1.0, +0.014 at lr=0.25, and -0.002 at lr=-0.05). The update rule is not minimizing training error. It moves prototypes toward separability under the channel, and the two objectives are not the same. Small steps produce a model that is closer to the noise-free optimum and no better adapted to the device.

2. Early stopping on training error is therefore counterproductive: Holding learning rate and every other factor fixed, disabling early stopping raises the effect from +0.030 to +0.049. The stopping rule reverts updates because they increase measured training error, but those same updates improve held-out accuracy through the noisy channel. Combined with the precision measurement that follows, the criterion is both noisy and not aligned with the quantity being optimized.

Why the stopping rule reverts so many candidate updates is visible in the per-epoch training-error trajectories. In most recorded runs a single epoch of the update rule raised measured training error rather than lowering it, in some cases by more than 0.1, and the rule then restored the previous prototypes. The trajectories might suggest that the update rule overshoots and would benefit from a smaller step; Supplementary Table S1 shows otherwise, since smaller steps eliminate the mitigation effect rather than improving it. Rising training error alongside improving held-out accuracy is not a pathology here; it is what adaptation to the channel looks like when training error is measured as a proxy for a different objective. The dissociation runs in both directions: in the runs where retraining against ideal logic did reduce training error, held-out AUC under noise nonetheless fell.

There is a second, measurable obstruction. Arms B and C begin from identical prototypes and differ only in the channel through which training error is measured, so any difference in their epoch-0 error is pure measurement noise introduced by the channel. Reading the identical model through the noisy channel inflates its apparent training error by about 0.07 on average, whereas the epoch-to-epoch changes on which early stopping makes its keep-or-revert decision average about half that (Figure S1). The noise on the selection signal is therefore roughly twice the signal itself.

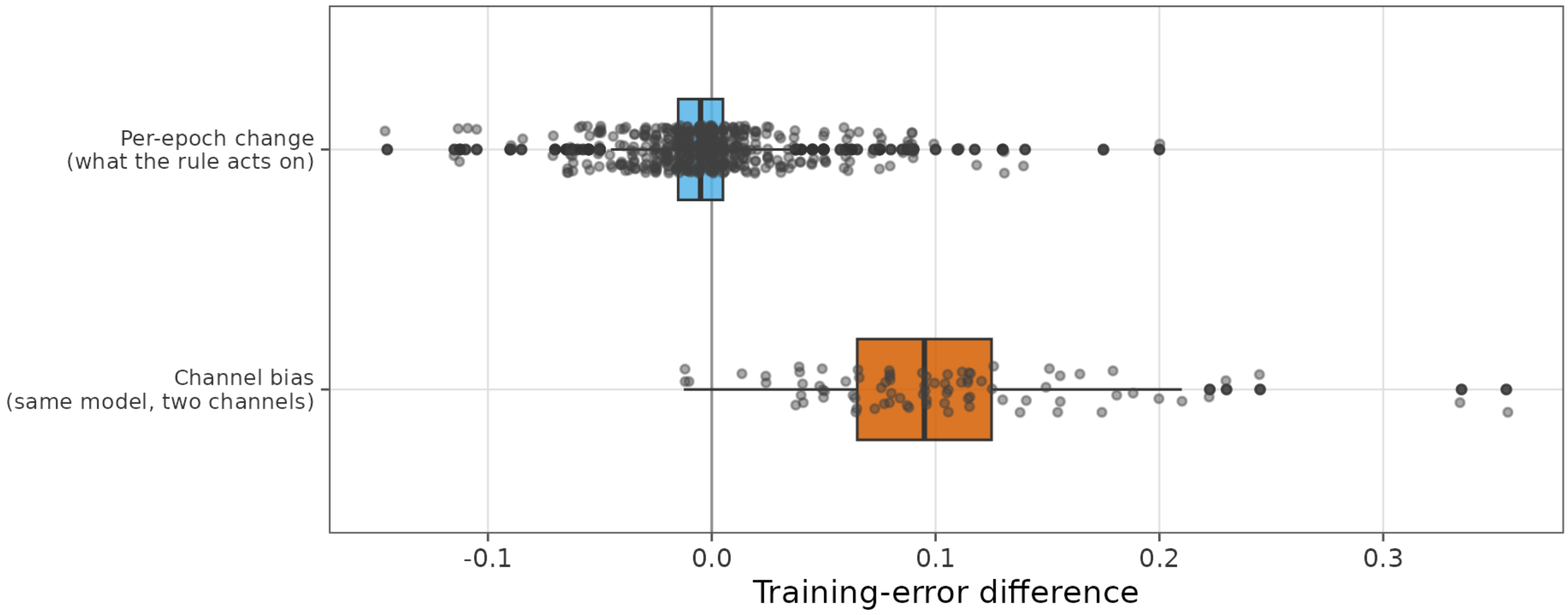

**Figure S1:** The stopping rule selects on a signal smaller than its own measurement error. Arms B and C begin from identical prototypes, so the difference between their epoch-0 training errors is pure measurement noise introduced by the channel (orange). That bias is compared against the per-epoch error changes on which early stopping makes its keep-or-revert decision (blue). The noise on the criterion is roughly twice the signal it must detect, which is why most candidate updates are reverted regardless of merit.

This measurement does not refute the mechanism, but it bounds what the stopping rule can resolve: it makes keep-or-revert decisions on a quantity whose measurement error is about twice the effect it is trying to detect. Two consequences follow. First, arm C reverts more often than it should, a noisy error estimate makes improvements harder to certify, which is why C-A is exactly zero in 26 of the 83 replicates in Table 10. Second, and against the simplest noise explanation, the updates arm C does admit improved held-out AUC in 53 of 57 instances. Pure selection on noise would not produce that asymmetry, so the channel is carrying genuine signal despite the poor signal-to-noise ratio of the stopping criterion itself.

The prescription follows directly. For a training-error criterion to be usable at all, the standard error of the estimate must fall well below the per-epoch change it is meant to detect, which requires substantially more shots per evaluation or a criterion averaged over several epochs rather than acting on a single noisy comparison. Table S1 shows the more effective remedy: since the updates the rule reverts are the ones that help through the channel, the criterion should be keyed on held-out performance measured through that channel, or dispensed with within a fixed epoch budget.

## SUPPLEMENTARY NOTE 2

The inference pipeline executed as gates on the QPU

Every hardware result above executes a compiled diagonal. To establish where the uncompressed architecture actually stops, we ran the inference path without compression on *ibm_cleveland*: each query is encoded, positionally permuted by the digital module-$2^N$ adder and bundled by the SPA sandwich as gates, then scored against the compiled prototype with the compute-uncompute test. At 4x4 inputs and D=8 this is 16 permuted feature oracles per query, which routes to 265 two-qubit gates at depth 969, twenty-two times the compiled circuit, and past the ~250-gate point at which compiled circuits of that size reach chance under the noise model (Table 7). The compiled query for the same samples was executed in the same batch on the same pinned qubits, so the two are directly comparable (Table S2).

| Query circuit | Routed CZ | Depth | Shots | Accuracy | ROC-AUC | Noise-model AUC |
|---|---|---|---|---|---|---|
| Compressed (one diagonal) | 12 | 47 | 4,096 | 0.610 ($p=0.001$) | 0.679 ($p<0.0001$) | 0.739 |
| Compressed | 12 | 47 | 16,384 | 0.660 ($p<0.0001$) | 0.734 ($p<0.0001$) | 0.750 |
| Uncompressed (encode→permute→SPA) | 265 | 969 | 4,096 | 0.570 ($p=0.028$) | 0.571 ($p=0.042$) | 0.645 |
| Uncompressed | 265 | 975 | 16,384 | 0.520 ($p=0.31$) | 0.569 ($p=0.047$) | 0.684 |

**Table S2:** Compressed versus uncompressed inference on *ibm_cleveland* (4x4 inputs, D=8, 200 training samples, the same 200-sample balanced test set in every row, pinned layout, one batch per shot level; p-values are exact binomial for accuracy and a 20,000-draw label-permutation test for AUC).

**The uncompressed inference pipeline retains a weak but reproducible class-level signal on hardware, and not more than that –** In two independent executions on identical samples it returns AUC 0.571 and 0.569 (permutation $p=0.042$ and 0.047) at 265 routed two-qubit gates, above chance, twice, at a depth where the compiled sweep predicts none. Accuracy, however, is above chance in only one of the two executions, and the per-sample margins of the two executions correlate at $r=-0.10$: the class-level shift is real, but individual similarity estimates sit at the device’s noise floor. We therefore describe this as the digital permutation and SPA bundling constructions executing on a processor and preserving a measurable trace of the classification signal. The compiled circuit on the identical samples reaches 0.734, so compression is worth ~0.16 AUC at this configuration; that is the measured price of executing the arithmetic rather than compiling it, and the quantitative content of the depth wall.

**Shots separate the two failure modes cleanly –** Quadrupling the shot count moves the compiled circuit to its noise-model prediction (0.679→0.734 against 0.750 predicted): at 12 gates the residual error was measurement statistics. The uncompressed circuit does not move (0.571→0.569 against 0.684 predicted), and its shortfall from the model widens from 0.07 to 0.12 as the shot noise is removed. At 265 gates the limiting error is therefore not measurement precision but device error the calibration-derived Markovian model does not represent, the same discrepancy documented in Table 8, now isolated in a single paired experiment. We also tested whether a smaller training set sharpens the prototype’s phase profile enough to help (40, 60, 100, and 200 samples, three seeds each, under the noise model): it does not, the uncompressed prediction being flat at 0.644-0.656 across the range. The uncompressed number is thus not a tuning artifact; it is where this device places this circuit.

What this bounds is now explicit. At 8x8 inputs the uncompressed query alone would cost ~644 two-qubit gates at D=8, and at D=16 the 4x4 query costs ~610; neither is executable. The uncompressed prototype, at 104-105 gates, is out of reach at every configuration. The end-to-end quantum inference path therefore executes today only at the smallest input and dimensionality we study, and at the edge of the device’s noise floor.